\providecommand{\reserveinserts}[1]{}
\documentclass[AMA,STIX1COL]{WileyNJDv5}
\articletype{Research Article}
\journal{Mathematical Methods in the Applied Sciences}
\startpage{1}
\hypersetup{hidelinks}

\usepackage{bm}
\usepackage{mathtools}
\usepackage{booktabs}
\usepackage{microtype}

\graphicspath{{figures/}}

\newcommand{\E}{\mathbb{E}}
\newcommand{\dd}{\mathrm{d}}
\newcommand{\R}{\mathbb{R}}
\newcommand{\bX}{\mathbf{X}}
\newcommand{\bY}{\mathbf{Y}}
\newcommand{\bZ}{\mathbf{Z}}
\newcommand{\bA}{\mathbf{A}}
\newcommand{\bB}{\mathbf{B}}
\newcommand{\bR}{\mathbf{R}}
\newcommand{\bW}{\mathbf{W}}

\newcommand{\OverviewLegend}{Direction-dependent estimation of causal information flow under partial observation. (a) The state splits into an observed block $\bX_t$ and a latent block $\bY_t$, with drift affine in $\bY$ and diffusion depending on $\bX$ alone. (b) The conditional Gaussian filter computes the posterior of the latent block. (c) The forward estimator uses the filtered posterior mean (Theorem~\ref{thm:invariance}), and the reverse estimator uses joint draws from the same posterior (Theorem~\ref{thm:recovery}). A separable coefficient representation reduces reverse-flow estimation to $B$ one-dimensional regressions.}

\newcommand{\SamplingLegend}{Effect of posterior sampling on the reverse channel $T_{X_1\to Y_0}$ of the four-dimensional linear system. (a) Exact reference, posterior-mean estimate and estimate using $S=10$ joint draws per time step, with one standard deviation over $K=10$ repetitions. (b) Relative errors as the number of posterior draws increases; individual repetitions and their mean are shown on a logarithmic scale. The posterior-mean result corresponds to $S=0$. This is a separate sampling experiment from Table~\ref{tab:reverse}.}

\newcommand{\NxLegend}{Estimation at fixed separable rank against the size of the observed block, on the linear system of Sec.~\ref{sec:numdim}. (a) Signed relative deviation of $T_{X_1\to Y_0}$ from the closed form, means over $K=20$ repetitions with bars of one standard error. (b) Time per repetition of the regression stage and of the filter recursion.}

\newcommand{\NetworkLegend}{Causal network of the coupled Pacific system, in nats per two months. (a) Forward channels, drawn only where the 95\% interval excludes zero, the wind-burst ones in vermilion and the thermocline ones in blue. The dashed arrow is the reverse channel $T_{T_C\to\tau}$, $+1.49$ with interval $[+0.96,+2.22]$. (b) The four resolved forward channels with bootstrap intervals.}

\newcommand{\EpochLegend}{Evolution of the forward channels. (a) Local time-window estimates of the four resolved channels in 21-year windows stepped by one year, with the full-record value dashed where it falls inside the panel. (b) Difference of the two epoch estimates with the 2.5 and 97.5 percentiles of its bootstrap distribution. The number beside each label is $P_{\rm boot}(\Delta T>0)$, the fraction of replicate pairs in which the later epoch is larger. Filled symbols highlight the two changes discussed in the text.}

\begin{document}

\title{Recovering causal information flow in partially observed dynamical systems}

\author[1]{Yuan Yang}
\author[1]{Jin Cheng}
\authormark{YANG ET AL.}
\titlemark{Information flow under partial data}
\address[1]{\orgdiv{School of Mathematical Sciences}, \orgname{Fudan University},
\orgaddress{Shanghai 200433, China}}
\corres{Jin Cheng, School of Mathematical Sciences, Fudan University, Shanghai 200433, China.
\email{jcheng@fudan.edu.cn}}

\abstract[Abstract]{
Information flow quantifies directional contributions to marginal entropy rates using the governing equations and state distribution. Partial observations complicate its estimation because the distribution of hidden variables is unknown. For a broad class of nonlinear stochastic systems relevant to multiscale and turbulent dynamics, we derive recovery formulas using the latent posterior inferred through data assimilation. In the latent-to-observed direction, the hidden variable is the regression response, and its exact filtered mean preserves the required conditional regression and thus the population flow. In the reverse direction, the hidden variable is the predictor, so mean substitution generally changes the regression itself. Joint sampling from the exact posterior recovers the population flow. Neither direction requires full-state density estimation. For separable model coefficients, the posterior-based reverse-flow estimator requires only univariate regressions, whose number is independent of the observed-state dimension for a fixed number of source basis functions. In the linear benchmarks, grid regression after joint sampling reduces relative deviations from $41$--$170\%$ to at most $5.6\%$. We apply the framework to El Ni\~no, where hidden ocean dynamics and stochastic atmospheric variability contribute to irregular and sometimes extreme climate events. Using 78 years of tropical Pacific temperature and pressure records and a multiscale model, we quantify hidden ocean-atmosphere feedbacks, including a stochastic feedback from central-Pacific temperature to wind-burst variability mediated entirely by state-dependent noise. The estimates suggest a stronger entropy-increasing influence of wind bursts in the central Pacific and a weaker entropy-reducing influence of thermocline adjustment in the eastern Pacific after 1999.
}


\maketitle
\thispagestyle{plain}

\section{Introduction}\label{sec:intro}
Causal inference seeks to determine how different components of a dynamical system influence one another \cite{RungeTimeSeries2023,Campos2023,Liang2016}. Accurate prediction alone does not establish which processes are responsible for the observed behavior \cite{Brunton2016,Kalnay2002}. Methods such as Granger causality \cite{Granger1969}, transfer entropy \cite{Schreiber2000} and convergent cross mapping \cite{Sugihara2012} infer directional relationships from time series. When relevant variables are unobserved, these relationships may reflect indirect interactions or common causes \cite{Campos2023,Monster2017,Runge2019}. Information flow offers a complementary measure of causal influence based on the governing equations and the state distribution \cite{Liang2008,Liang2013,LiangKleeman2005}. It quantifies the contribution of a source variable to the marginal entropy rate of a receiver and satisfies the principle of nil causality: the flow vanishes if the receiver dynamics do not depend on the source \cite{Liang2014,Liang2016}.

Computing information flow in realistic dynamical systems presents two difficulties. Direct evaluation requires marginal and conditional densities of the joint state, which become difficult to estimate as the number of variables increases \cite{Stone1980}. Linear Gaussian systems admit covariance-based expressions \cite{Liang2014}, but linear approximations may miss the effects of nonlinear interactions and state-dependent noise \cite{MajdaWang2006,Wang2009Stationary}. Earlier work on analytical dimensional reduction \cite{YangCheng2026} alleviates the density-estimation problem, although the remaining estimation for flow into the latent block can still be high-dimensional. A second difficulty is that many interacting variables cannot be measured directly \cite{ZhangHuangCheng2021,ChenChengEtAl2021,NiuLuCheng2019}. Both problems occur, for example, in the coupled tropical Pacific, where surface temperatures interact with wind bursts, ocean currents and thermocline variations on different timescales \cite{Bjerknes1969,Jin1997}, but surface records alone provide limited information about subsurface and atmospheric dynamics.

Data assimilation combines observations with a dynamical model to infer the conditional distribution of the hidden state \cite{Carrassi2018,Kalnay2002,YinHeRen2025,NabatiHajrajabi2025,SuiEtAl2025,DingLuCheng2018}. One use of these distributions in causal analysis is to measure how much uncertainty is removed by additional observations through a comparison of filtering and smoothing distributions \cite{AndreouChenBollt2026}. Here the conditional distribution is used to recover the information flow defined by the dynamics. Even an optimal state estimate in the mean-square sense can give an inaccurate information-flow estimate: replacing the latent state by its posterior mean changes its distribution. The question is which aspects of that distribution must be retained. We study this question in a class of nonlinear stochastic systems that encompasses models of multiscale and turbulent dynamics and admits closed equations for the filtering distribution \cite{ChenMajda2016,ChenMajda2018}. The tractable posterior allows us to isolate the effect of uncertainty in the latent state from errors introduced by approximate filtering.

The answer depends on the direction of information flow (Fig.~\ref{fig:overview}). The analytical reductions reveal that the latent variable acts as the regression response for latent-to-observed flow and as the predictor in the reverse direction. In the first case, the tower property of conditional expectations guarantees that regressing the exact filtered mean on the observed receiver gives the same regression function as using the true latent variable. The posterior mean alone therefore suffices to recover the population flow, even when uncertainty in the hidden state is large. In the reverse direction, replacing the latent predictor by its mean generally changes the regression functions and their derivatives. Joint samples from the exact posterior restore the joint state distribution needed in this case. These probabilistic recovery identities do not depend on Gaussianity, although the analytical reductions require structure in the governing equations. Neither direction requires full-state density estimation. For separable model coefficients, the required conditional statistics can be estimated from the latent posterior using univariate regressions \cite{pires2024information}, whose number is independent of the observed-state dimension for a fixed number of source basis functions.

We validate the theory using linear and nonlinear stochastic systems and examine the effect of neglecting posterior uncertainty. We then analyze 78 years of tropical Pacific climate records using a nonlinear multiscale coupled ocean--atmosphere model developed to represent the complexity of El Ni\~no \cite{ChenFangYu2022}. The aim is to quantify interactions between observed surface variables and hidden oceanic and atmospheric processes, assess the role of state-dependent stochastic forcing alongside drift-induced interactions, and investigate how these contributions vary across climate epochs and ENSO phases.

\section{Information flow under partial observation}\label{sec:flow}

\subsection{General formulation}\label{sec:general}

Consider a diffusion process
\begin{equation}\label{eq:general}
\dd\bZ_t = \mathbf F(\bZ_t,t)\,\dd t + \bB(\bZ_t,t)\,\dd\bW_t,
\qquad \bZ_t=(\bX_t,\bY_t),
\end{equation}
where $\bW_t$ is a standard $m$-dimensional Wiener process and $\bB$ is a $(n_x+n_y)\times m$ diffusion matrix. The state comprises the observed variables $\bX_t\in\R^{n_x}$ and the unobserved (latent) variables $\bY_t\in\R^{n_y}$. For two distinct coordinates $z_j$ and $z_i$, the information flow from $z_j$ to $z_i$ is defined by the dynamics and the state distribution \cite{Liang2016},
\begin{equation}\label{eq:if}
T_{j\to i}=-\int \rho_{j|i}\,\partial_i(F_i\rho_{\setminus j})\,\dd\mathbf z
+\tfrac12\int \rho_{j|i}\,\partial_i^2(\Sigma_{ii}\rho_{\setminus j})\,\dd\mathbf z,
\end{equation}
where $F_i$ is the $i$-th drift component, $\Sigma_{ii}=[\bB\bB^\top]_{ii}$ is the corresponding diffusion intensity, $\rho_{\setminus j}$ is the marginal density of all coordinates except $z_j$, and $\rho_{j|i}$ is the conditional density of $z_j$ given $z_i$. The operator $\partial_i$ denotes differentiation with respect to $z_i$, and the integrals extend over the full state. The two terms quantify the drift-induced and diffusion-induced contributions to the marginal entropy rate of the receiver. Positive and negative flows correspond to entropy-increasing and entropy-reducing contributions, respectively. The principle of nil causality ensures zero flow in the absence of the corresponding dynamical coupling.

With known dynamical coefficients and observations of the path $\bX_{0:t}$, the remaining challenge is to evaluate Eq.~\eqref{eq:if} using information about the latent state inferred from this path \cite{ChengLiu2020}. We first consider a system structure for which the relevant distributional quantities can be obtained analytically.

\subsection{Conditionally Gaussian nonlinear systems and filtering}\label{sec:cgns}\label{sec:filter}

Many nonlinear stochastic models retain a nonlinear dependence on the resolved variables while the unresolved variables enter the drift affinely. Examples range from reaction--diffusion models in neuroscience and ecology to models of turbulent fluid and geophysical flows (see Ref.~\cite{ChenMajda2018} for a gallery and Ref.~\cite{MajdaBook2009} for the geophysical background). It also underlies physics-based reduced models and learned stochastic surrogates \cite{ChenMajda2016,AndreouChen2025,ChenCGKN2025,ChenCGNSDE2024}. Here we consider the system

\begin{align}
\dd\bX &= \bigl[\bA_0(\bX,t) + \bA_1(\bX,t)\bY\bigr]\dd t
        + \bB_1(\bX,t)\,\dd\bW_X, \label{eq:cgns}\\
\dd\bY &= \bigl[\mathbf{a}_0(\bX,t) + \mathbf{a}_1(\bX,t)\bY\bigr]\dd t
        + \bB_2(\bX,t)\,\dd\bW_Y, \nonumber
\end{align}
where $\bW_X\in\R^{n_x}$ and $\bW_Y\in\R^{n_y}$ are independent standard Wiener processes. All coefficients may depend nonlinearly on $\bX$ and explicitly on time. Under continuous observation of $\bX$, a Gaussian initial conditional law, positive definite $\bB_1\bB_1^\top$ and the usual well-posedness and filtering conditions, the posterior has the form \cite{ChenMajda2016,Oksendal2003}
\begin{equation}\label{eq:cond}
\mathcal L\bigl(\bY_t\mid\mathcal F_t^X\bigr)=\mathcal N(\mu_t,\bR_t),
\end{equation}
where $\mathcal F_t^X=\sigma\{\bX_s:0\le s\le t\}$, $\mu_t=\E[\bY_t\mid\mathcal F_t^X]$ and $\bR_t=\mathrm{Cov}(\bY_t\mid\mathcal F_t^X)$. The conditional mean and covariance obey the closed filtering equations \cite{Kalman1960,KalmanBucy1961,Jazwinski1970,ChenMajda2016}
\begin{align}
\dd\mu &= \bigl(\mathbf{a}_0+\mathbf{a}_1\mu\bigr)\dd t
          +\bR\bA_1^\top(\bB_1\bB_1^\top)^{-1}
          \bigl[\dd\bX-(\bA_0+\bA_1\mu)\dd t\bigr],\label{eq:kbf}\\
\dot\bR &= \mathbf{a}_1\bR+\bR\mathbf{a}_1^\top+\bB_2\bB_2^\top
          -\bR\bA_1^\top(\bB_1\bB_1^\top)^{-1}\bA_1\bR, \nonumber
\end{align}
In Eq.~\eqref{eq:kbf}, the coefficients are evaluated along the observed path. Although the full system can exhibit strongly non-Gaussian statistics, the filtering problem reduces to the evolution of a mean vector of dimension $n_y$ and a covariance matrix of size $n_y\times n_y$.

The affine dependence of the drift on $\bY$ and the dependence of the diffusion on $\bX$ alone are sufficient for the analytical reductions that follow, together with the smoothness, integrability, and boundary conditions used below. Conditional Gaussianity plays a different role: it provides an exact and tractable representation of the latent posterior. In the following, we derive the identities at a fixed time, suppressing explicit time dependence for clarity. Under stationary and ergodic sampling of the relevant variables, the population expectations can be estimated by time averages and the regression functions fitted from the sampled distribution.

\begin{figure}[t]
\includegraphics[width=\textwidth]{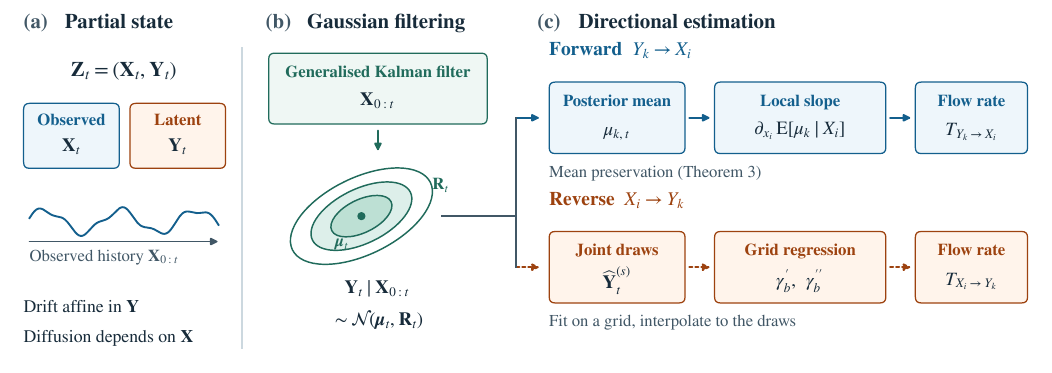}
\caption{\protect\OverviewLegend}
\label{fig:overview}
\end{figure}

\subsection{Directional reductions}\label{sec:reductions}

The information-flow identity and the filtering equations above are standard, and the two reductions below were derived in Ref.~\cite{YangCheng2026}. We recall them here to fix notation and to make the directional asymmetry explicit; the manipulations use standard integration-by-parts arguments \cite{Stein1981}. \begin{theorem}\label{thm:forward}
Assume that the observed drift is affine in $\bY$, the observed diffusion depends only on $\bX$, as in Eq.~\eqref{eq:cgns}, and that the densities and coefficients are sufficiently smooth and integrable for differentiation under the integral and for all boundary terms to vanish. Then at any fixed time the information flow from a latent variable $Y_k$ to an observed variable $X_i$ is
\begin{equation}\label{eq:forward}
T_{Y_k\to X_i}
 = \E\!\left[\,[\bA_1(\bX)]_{ik}\,
   \frac{\partial\,\E[Y_k\mid X_i]}{\partial x_i}\right].
\end{equation}
\end{theorem}

\noindent Equation~\eqref{eq:forward} requires only the slope of a univariate conditional mean, $\E[Y_k\mid X_i=x_i]$, evaluated at the observed receiver. The posterior mean can supply this regression, as shown in Theorem~\ref{thm:invariance}. The flow vanishes when $[\bA_1]_{ik}=0$, in agreement with nil causality.

For the reverse reduction, write
\begin{equation}\label{eq:bayes}
\mathcal I_i f(\mathbf z_{\setminus x_i})
 = \int f(\mathbf z)\,\rho_{X_i\mid Y_k}(x_i\mid y_k)\,\dd x_i,
\end{equation}
with all coordinates other than $x_i$ held fixed.

\begin{theorem}\label{thm:reverse}
Let the drift of the latent block be affine in $\bY$ with coefficients that depend on $\bX$, and let its diffusion depend on $\bX$ alone, as in Eq.~\eqref{eq:cgns}, under the same smoothness, integrability, and boundary conditions as in the preceding theorem. Then at any fixed time
\begin{equation}\label{eq:reverse}
T_{X_i\to Y_k} = \E\!\left[
 \frac{\partial\phi_0}{\partial y_k}
 + \sum_{j=1}^{n_y} Y_j\,\frac{\partial\phi_1^{(j)}}{\partial y_k}
 + \frac12\,\frac{\partial^2\psi}{\partial y_k^2}\right],
\end{equation}
with
\begin{equation}\label{eq:phi}
\begin{aligned}
\phi_0(y_k;x_{\setminus i}) &= \int a_{0,k}(x_i,x_{\setminus i})\,
 \rho_{X_i\mid Y_k}(x_i\mid y_k)\,\dd x_i,\\
\phi_1^{(j)}(y_k;x_{\setminus i}) &= \int a_{1,kj}(x_i,x_{\setminus i})\,
 \rho_{X_i\mid Y_k}(x_i\mid y_k)\,\dd x_i,\\
\psi(y_k;x_{\setminus i}) &= \int \Sigma_{Y,kk}(x_i,x_{\setminus i})\,
 \rho_{X_i\mid Y_k}(x_i\mid y_k)\,\dd x_i.
\end{aligned}
\end{equation}
\end{theorem}

\noindent Each integral in Eq.~\eqref{eq:phi} uses the marginal conditional density of $X_i$ given $Y_k$, with the other observed coordinates $x_{\setminus i}$ held fixed as parameters. This allows the factors depending on $x_{\setminus i}$ in a separable coefficient to be taken outside the integral (Sec.~\ref{sec:expansion}). In contrast to Eq.~\eqref{eq:forward}, the reverse flow includes a diffusion contribution whenever the conditional noise-intensity function has nonzero mean curvature. When $X_i$ enters neither the drift nor the diffusion of $Y_k$, the coefficient integrals are independent of $y_k$ and all derivatives vanish, recovering nil causality.

\section{Direction-dependent recovery from the latent posterior}\label{sec:recovery}

\subsection{Forward flow: sufficiency of the posterior mean}\label{sec:fwdmean}

The only quantity in Eq.~\eqref{eq:forward} involving the latent variable is the conditional regression of $Y_k$ on the observed receiver $X_i$. The following result shows that the exact filtered mean preserves this regression.

\begin{theorem}\label{thm:invariance}
Let $\mu_{k,t}=\E[Y_{k,t}\mid\mathcal F_t^X]$ be the exact conditional mean of the latent coordinate given the record, and let $Y_{k,t}$ be square-integrable. Then at every $t$,
\begin{align}
\E[Y_{k,t}\mid X_{i,t}] &= \E[\mu_{k,t}\mid X_{i,t}],\label{eq:invariance}\\
\mathrm{Var}(Y_{k,t}\mid X_{i,t}) &= \mathrm{Var}(\mu_{k,t}\mid X_{i,t})
 + \E[R_{kk,t}\mid X_{i,t}].\nonumber
\end{align}
\end{theorem}

\begin{proof}
Fix $t$ and abbreviate $Y=Y_{k,t}$, $\mu=\mu_{k,t}$, $\mathcal G=\sigma(X_{i,t})$ and $\mathcal F=\mathcal F_t^X$. The receiver $X_{i,t}$ belongs to the observed record, so $\mathcal G\subseteq\mathcal F$. Since $\mu=\E[Y\mid\mathcal F]$, the tower property gives
\begin{equation*}
\E[Y\mid\mathcal G]=\E\bigl[\E[Y\mid\mathcal F]\mid\mathcal G\bigr]=\E[\mu\mid\mathcal G].
\end{equation*}
For the variance identity, set $\varepsilon=Y-\mu$ and $m=\E[\mu\mid\mathcal G]$. Conditional Jensen's inequality gives $\mu\in L^2$, so the products below are integrable. As $\mu-m$ is $\mathcal F$-measurable and $\E[\varepsilon\mid\mathcal F]=0$, the cross term vanishes:
\begin{equation*}
\E[\varepsilon(\mu-m)\mid\mathcal G]
=\E\bigl[(\mu-m)\E[\varepsilon\mid\mathcal F]\mid\mathcal G\bigr]=0.
\end{equation*}
Now $Y-\E[Y\mid\mathcal G]=\varepsilon+(\mu-m)$ and $\E[\varepsilon^2\mid\mathcal F]=R_{kk,t}$. Consequently,
\begin{align*}
\mathrm{Var}(Y\mid\mathcal G)
 &=\E[(\mu-m)^2\mid\mathcal G]+\E[\varepsilon^2\mid\mathcal G]\\
 &=\mathrm{Var}(\mu\mid\mathcal G)+\E[R_{kk,t}\mid\mathcal G],
\end{align*}
which proves the second identity.
\end{proof}

The two conditional means in Eq.~\eqref{eq:invariance} are versions of the same regression function of $x_i$. Under the regularity of Theorem~\ref{thm:forward}, we use a common differentiable version, so the two slopes in Eq.~\eqref{eq:forward} agree at the receiver. Substituting this common slope gives
\begin{equation}\label{eq:fwdmean}
T_{Y_k\to X_i}\bigl[\mu\bigr]=T_{Y_k\to X_i},
\end{equation}
where the left-hand side uses the regression of $\mu_{k,t}$ on $X_{i,t}$. Even when the posterior variance is large and individual realizations of $Y_k$ are poorly reconstructed, the conditional mean function and its slope are preserved exactly. The conditional variance of the regression response is reduced by $\E[R_{kk,t}\mid X_{i,t}]$, which can also improve the numerical stability of the regression. This identity follows from the tower property and holds for an exact conditional mean regardless of whether the posterior is Gaussian.

\subsection{Reverse flow: why the posterior mean is insufficient}\label{sec:kappa}

In Eq.~\eqref{eq:phi}, the latent receiver $Y_k$ is the regression predictor. Using its filtered mean instead changes the variable on which the coefficient functions are conditioned. This can alter both the regression functions and their derivatives. In particular, by the law of total variance,
\begin{equation*}
\mathrm{Var}(\mu_k)=\mathrm{Var}(Y_k)-\E[R_{kk}].
\end{equation*}
The distribution of the predictor thus loses part of its variability when the posterior mean is substituted. Consider a linear Gaussian system with an exact filter and Gaussian initial law. Suppose the only terms in the latent receiver's coefficients that depend on $X_i$ are in the additive drift term $aX_i$. In Eq.~\eqref{eq:phi}, integrating any coefficient independent of $x_i$ leaves it unchanged because the conditional density integrates to one. Its derivative with respect to $y_k$ thus vanishes. The only remaining derivative in Eq.~\eqref{eq:reverse} is $a\,\partial_{y_k}\E[X_i\mid Y_k=y_k]$. For $\mathrm{Var}(Y_k)>0$, the joint Gaussian law gives an affine regression with slope $\mathrm{Cov}(X_i,Y_k)/\mathrm{Var}(Y_k)$, and hence
\begin{equation*}
T_{X_i\to Y_k}=a\,\frac{\mathrm{Cov}(X_i,Y_k)}{\mathrm{Var}(Y_k)}.
\end{equation*}
The residual $Y_k-\mu_k$ has conditional mean zero given the observed record, so it is uncorrelated with the observed $X_i$:
\begin{equation*}
\E\bigl[(X_i-\E X_i)(Y_k-\mu_k)\bigr]
=\E\bigl[(X_i-\E X_i)\E[Y_k-\mu_k\mid\mathcal F_t^X]\bigr]=0.
\end{equation*}
The filtered mean and $X_i$ are jointly Gaussian because the filter in the linear Gaussian system is affine in the Gaussian observations. If $\mathrm{Var}(\mu_k)>0$, the regression on $\mu_k$ is therefore also affine. Its slope has the same covariance in the numerator and a different predictor variance:
\begin{align*}
T_{X_i\to Y_k}[\mu]
 &=a\,\frac{\mathrm{Cov}(X_i,\mu_k)}{\mathrm{Var}(\mu_k)}
 =\frac{\mathrm{Var}(Y_k)}{\mathrm{Var}(\mu_k)}\,T_{X_i\to Y_k}.
\end{align*}
Thus the magnitude of a nonzero flow is overestimated if $\E[R_{kk}]>0$. In nonlinear systems, changes in regression slopes and curvatures generally cannot be expressed by a single variance ratio. Sampling the posterior offers a way to retain the distribution of the predictor and its dependence on the other latent variables.

\subsection{Reverse flow: recovery by joint posterior sampling}\label{sec:draws}

Let $\hat{\bY}_t$ be a joint draw from the exact conditional law of $\bY_t$ given $\mathcal F_t^X$. In the conditionally Gaussian model, this posterior is available analytically as $\mathcal N(\mu_t,\bR_t)$, so a draw can be generated as $\hat{\bY}_t=\mu_t+L_t\eta_t$, where $L_tL_t^\top=\bR_t$ and $\eta_t\sim\mathcal N(0,\mathbf I_{n_y})$ is independent of the observed path. The Gaussian form is an implementation feature of this model rather than a condition in the recovery identity; in other settings, sampling from a particle filter or an ensemble Kalman filter can be considered. The identity below concerns the law at each time; independent draws over time are one possible implementation.

\begin{lemma}\label{lem:joint}
Suppose $\hat{\bY}_t$ has the same conditional law as $\bY_t$ given $\mathcal F_t^X$. Then
\begin{equation}\label{eq:jointlaw}
(\bX_t,\hat{\bY}_t)\stackrel{d}{=}(\bX_t,\bY_t).
\end{equation}
\end{lemma}

\begin{proof}
Let $K_t(\omega,\dd\mathbf y)$ be a common version of the conditional laws of $\bY_t$ and $\hat{\bY}_t$ given $\mathcal F_t^X$. For Borel sets $A\subseteq\R^{n_x}$ and $C\subseteq\R^{n_y}$, observe that $\{\bX_t\in A\}\in\mathcal F_t^X$. Taking the conditional expectation of the product of the two indicators gives
\begin{align*}
\mathbb P(\bX_t\in A,\hat{\bY}_t\in C)
 &=\E\bigl[\mathbf{1}_{\{\bX_t\in A\}}K_t(\omega,C)\bigr]\\
 &=\mathbb P(\bX_t\in A,\bY_t\in C).
\end{align*}
These rectangles generate the Borel sigma-field on $\R^{n_x+n_y}$. Since the two probability laws agree on all such rectangles, they agree on every Borel set.
\end{proof}

Since Eq.~\eqref{eq:reverse} depends on the latent state only through the joint state distribution, Lemma~\ref{lem:joint} implies the following recovery result.

\begin{theorem}\label{thm:recovery}
Under the assumptions of Theorem~\ref{thm:reverse} and Lemma~\ref{lem:joint}, suppose $\phi_0$ and $\phi_1^{(j)}$ are continuously differentiable in $y_k$, $\psi$ is twice continuously differentiable in $y_k$, the derivatives in Eq.~\eqref{eq:reverse} are bounded, and $\E|Y_j|<\infty$ for each $j$. Let $P_t$ and $\hat P_t$ denote the joint laws of $(\bX_t,\bY_t)$ and $(\bX_t,\hat{\bY}_t)$, respectively. Then the population information flow computed using the latter law satisfies
\begin{equation}\label{eq:recovery}
T_{X_i\to Y_k}[\hat P_t]=T_{X_i\to Y_k}[P_t].
\end{equation}
\end{theorem}

\begin{proof}
Lemma~\ref{lem:joint} gives $\hat P_t=P_t$. In particular, projecting both laws onto the coordinates $(X_i,Y_k)$ gives the same bivariate law, with $Y_k$ interpreted as $\hat Y_k$ under $\hat P_t$. Choose a common regular conditional law $Q(y_k,\dd x_i)$ for the source conditional on the receiver. Such a common version exists because the bivariate laws coincide. The integrals in Eq.~\eqref{eq:phi} can now be evaluated using $Q$ in both cases. For example,
\begin{equation*}
\phi_1^{(j)}(y_k;x_{\setminus i})
=\int a_{1,kj}(x_i,x_{\setminus i})\,Q(y_k,\dd x_i),
\end{equation*}
with $x_{\setminus i}$ held fixed. The same construction applies to $\phi_0$ and $\psi$. Using the common smooth versions of these functions makes their derivatives in $y_k$ identical for the two evaluations.

Write the integrand in Eq.~\eqref{eq:reverse} as
\begin{equation*}
H(\mathbf x,\mathbf y)
=\partial_{y_k}\phi_0(y_k;x_{\setminus i})
+\sum_{j=1}^{n_y}y_j\,\partial_{y_k}\phi_1^{(j)}(y_k;x_{\setminus i})
+\tfrac12\,\partial_{y_k}^2\psi(y_k;x_{\setminus i}).
\end{equation*}
Boundedness of the derivatives gives $|H|\le C(1+\sum_j|y_j|)$ for some finite $C$. Thus $H$ is integrable under $P_t$ and $\hat P_t$, since the laws coincide and the latent coordinates have finite first moments. Applying Eq.~\eqref{eq:reverse} under each law now gives
\begin{equation*}
T_{X_i\to Y_k}[\hat P_t]=\int H\,\dd\hat P_t=\int H\,\dd P_t=T_{X_i\to Y_k}[P_t].
\end{equation*}
\end{proof}

\noindent Joint draws retain the dependence between different latent coordinates, which matters in terms such as $Y_j\partial_{y_k}\phi_1^{(j)}$. A marginal posterior suffices in special cases, for example a purely diffusion-induced flow depending only on the receiver and the observed state, whereas joint draws cover all the terms in Eq.~\eqref{eq:reverse}. In numerical estimation, the accuracy also depends on the quality of the posterior, the fitted regression derivatives and the available sample size.

\subsection{Directional asymmetry}\label{sec:asym}

Table~\ref{tab:asym} summarizes how the role of the latent variable in the regression affects the posterior information needed for each direction.
\begin{table}[t]
\centering
\caption{Where the posterior enters the two directions. The latent variable is the regression response in the forward direction and the predictor in the reverse direction.}
\label{tab:asym}
\small
\begin{tabular}{@{}p{0.34\columnwidth}p{0.27\columnwidth}p{0.27\columnwidth}@{}}
\toprule
Property & Latent $\to$ observed & Observed $\to$ latent \\
\midrule
Role of latent variable & response & predictor \\
Sufficient posterior & filtered mean & joint law \\
Numerical form & conditional regression & joint posterior draws \\
Role of covariance & response variance & may affect flow \\
Key identity & tower property & equality of joint laws \\
Main sensitivity & mean and fit errors & posterior, fit and sampling errors \\
\bottomrule
\end{tabular}
\end{table}

A filter that represents the latent mean accurately but underestimates posterior variability can give a useful forward-flow estimate and a poor reverse-flow estimate. Evaluating a data-assimilation method for causal analysis requires taking into account the direction of the flow being estimated.

\section{Separable representation and numerical estimation}\label{sec:separable}

\subsection{Separable representation}\label{sec:expansion}

The forward flow already involves only a univariate regression. For the reverse flow, each function in Eq.~\eqref{eq:phi} depends on $y_k$ and $n_x-1$ observed coordinates. Direct multivariate regression of these functions can become expensive as $n_x$ increases. Consistent with the separability results of Pires et al.~\cite{pires2024information}, we represent the known coefficient functions in a common source basis to facilitate posterior-based estimation.

Suppose that the coefficients admit a common finite source basis $\{f_b\}_{b=1}^{B}$. Write $\mathbf x_{\setminus i}$ for the observed coordinates other than the source $x_i$. The three coefficients have the form
\begin{equation}\label{eq:basis}
\begin{aligned}
a_{0,k}(\mathbf x)&=\sum_{b=1}^{B} f_b(x_i)\,g_b(\mathbf x_{\setminus i}),\\
a_{1,kj}(\mathbf x)&=\sum_{b=1}^{B} f_b(x_i)\,h_b^{(j)}(\mathbf x_{\setminus i}),\\
\Sigma_{Y,kk}(\mathbf x)&=\sum_{b=1}^{B} f_b(x_i)\,\ell_b(\mathbf x_{\setminus i}).
\end{aligned}
\end{equation}
Define the univariate conditional expectations
\begin{equation}\label{eq:gamma}
\begin{aligned}
\gamma_b(y_k)&=\E[f_b(X_i)\mid Y_k=y_k],\\
\phi_0(y_k;\mathbf x_{\setminus i})&=\sum_{b=1}^{B} g_b(\mathbf x_{\setminus i})\,\gamma_b(y_k),\\
\phi_1^{(j)}(y_k;\mathbf x_{\setminus i})&=\sum_{b=1}^{B} h_b^{(j)}(\mathbf x_{\setminus i})\,\gamma_b(y_k),\\
\psi(y_k;\mathbf x_{\setminus i})&=\sum_{b=1}^{B} \ell_b(\mathbf x_{\setminus i})\,\gamma_b(y_k).
\end{aligned}
\end{equation}
Substituting these expressions into Eq.~\eqref{eq:reverse} gives the population formula
\begin{equation}\label{eq:reverse_separable}
\begin{aligned}
T_{X_i\to Y_k} &= \E[H_B(\bX,\bY)],\\
H_B(\mathbf x,\mathbf y)
 &=\sum_{b=1}^{B}
 \Bigg[
 \Bigg(g_b(\mathbf x_{\setminus i})+\sum_{j=1}^{n_y}y_j\,h_b^{(j)}(\mathbf x_{\setminus i})\Bigg)\gamma_b'(y_k)\\
 &\hspace{6.1em}+\tfrac12\,\ell_b(\mathbf x_{\setminus i})\,\gamma_b''(y_k)
 \Bigg].
\end{aligned}
\end{equation}
Under partial observation, the receiver $Y_k$ and the remaining latent variables are unavailable. Theorem~\ref{thm:recovery} permits the required conditional regressions and outer expectation to be evaluated using joint draws from the exact latent posterior.

With $N$ observed records or time samples and $S$ joint draws per observed sample, let $\widehat H_B$ be the integrand in Eq.~\eqref{eq:reverse_separable} with the derivatives replaced by their fitted values. The empirical estimate from these paired samples is
\begin{equation}\label{eq:reverse_estimator}
\widehat T_{X_i\to Y_k}
=\frac{1}{NS}\sum_{t=1}^{N}\sum_{s=1}^{S}
  \widehat H_B\bigl(\mathbf x_t,\hat{\mathbf y}_t^{(s)}\bigr).
\end{equation}
The average in Eq.~\eqref{eq:reverse_estimator} is a Monte Carlo approximation over posterior draws together with a regression approximation to $\gamma_b'$ and $\gamma_b''$. Joint draws are essential in the term $y_j h_b^{(j)}(\mathbf x_{\setminus i})\gamma_b'(y_k)$, where $y_j$ and the argument $y_k$ of $\gamma_b'$ must come from the same latent vector. The grid regressions estimate the two derivatives used in the empirical average, as described in Sec.~\ref{sec:alg} \cite{ChengZhangZhong2021}.

For polynomial coefficients and other functions admitting a finite separable representation, this reduction is exact. For a truncated expansion, its accuracy must be assessed at the level of the regression derivatives entering the information flow. The number of functions to be estimated is controlled by the number $B$ of source basis functions rather than the dimension $n_x$.

\subsection{Computational cost and estimation algorithm}\label{sec:alg}

Let $N$ be the number of time samples, $S$ the number of joint posterior draws per sample and $B$ the number of source basis functions. For one source--receiver pair, fitting the $B$ univariate regressions and their derivatives on $NS$ paired samples (when pooled) has a cost independent of $n_x$ at fixed $B$ and regression settings. After the regressions and coefficient factors have been evaluated, combining them in Eq.~\eqref{eq:reverse_estimator} requires at most
\begin{equation}\label{eq:cost}
O(NSB\,n_y)
\end{equation}
operations per channel. With $G$ grid nodes, at most $G$ local fits are required per basis function and derivative. After sorting the predictor values, each fit uses the samples in its bandwidth window. The regression cost depends on the sample size, the window occupancies and $G$. The overall cost also includes filtering, covariance sampling and evaluation of the coefficient factors. Section~\ref{sec:numdim} reports the regression and filtering times separately as the observed dimension increases.

Algorithm~\ref{alg:main} summarizes the numerical procedure and the implementation whose cost is described above. Local-linear regression estimates the first derivatives and local-quadratic regression estimates the second derivatives needed for the diffusion term. For reverse flow the fits are evaluated on a one-dimensional grid for each receiver.

\begin{algorithm}
\caption{Estimation of a single information-flow channel}
\label{alg:main}
\textbf{Input:} record $\{\mathbf x_t\}_{t=1}^{N}$ and model coefficients in Eq.~\eqref{eq:cgns}. For reverse flow, use a separable expansion with $B$ source basis functions, $S$ joint draws per observation, and a grid size $G$.
\begin{enumerate}\setlength{\itemsep}{1.2pt}\setlength{\topsep}{2pt}\setlength{\parsep}{0pt}
\item Run the filter in Eq.~\eqref{eq:kbf} to obtain $\mu_t$ and $\bR_t$.
\item For $Y_k\to X_i$, fit the regression of $\mu_{k,t}$ on $x_{i,t}$ and estimate its slope. Average the fitted slopes multiplied by $[\bA_1(\mathbf x_t)]_{ik}$ over $t$.
\item For $X_i\to Y_k$, generate joint posterior samples $\hat{\mathbf y}_t^{(s)}\sim\mathcal N(\mu_t,\bR_t)$, $s=1,\ldots,S$. Construct a grid of $G$ equally spaced nodes spanning the receiver draws. Using the pairs $(\hat y_{k,t}^{(s)},f_b(x_{i,t}))$, estimate the derivatives of $\gamma_b$ on the grid and linearly interpolate them to the receiver draws.
\item For the reverse channel, assemble $\widehat H_B$ using Eq.~\eqref{eq:reverse_separable} and report the average in Eq.~\eqref{eq:reverse_estimator}.
\item When estimating uncertainty from a time series, use a moving-block bootstrap appropriate to its temporal dependence.
\end{enumerate}
\end{algorithm}

Forward bandwidths follow a plug-in rule \cite{Fan1993,RuppertSheatherWand1995}. For each reverse fit, the first- and second-derivative bandwidths are $\widehat{\sigma}_{Y_k}(NS)^{-1/7}$ and $\widehat{\sigma}_{Y_k}(NS)^{-1/9}$, respectively, where $\widehat{\sigma}_{Y_k}$ is the sample standard deviation of the receiver draws (Sec.~S4.3 of the Supporting Information). We use a moving-block bootstrap \cite{Kunsch1989} in the climate application to account for temporal dependence. The resampling procedure and block lengths are described in Sec.~S4.2 of the Supporting Information.

\section{Numerical validation}\label{sec:validation}

\subsection{Directional information-flow recovery}\label{sec:numdir}

Section~S3.1 of the Supporting Information checks the analytic reductions against direct numerical evaluations of Eq.~\eqref{eq:if}. Here we assess the estimation procedure using simulated, partially observed records. Reverse estimates use the separable estimator in Eq.~\eqref{eq:reverse_estimator}. The test systems include linear stochastic systems in two, three and four dimensions \cite{YangCheng2026}, the Duffing oscillator (including a variant with state-dependent diffusion), FitzHugh--Nagumo \cite{FitzHugh1961,Nagumo1962} and Lorenz-63 \cite{Lorenz1963}. 
The systems are simulated with a time step of $0.01$ for $5$ time units after a burn-in of $10$ time units. We use $N=1000$ trajectories per repetition, with $K=50$ repetitions for the forward estimates and $K=20$ for the reverse estimates. Reference values are obtained from closed forms in the linear cases and independent full-state ensembles of $2\times10^4$ trajectories for each of ten seeds in the nonlinear cases, except for the symmetry-implied zero channel discussed below. For the forward channels, we also apply the same estimator using the true latent variables (the oracle).

\begin{table}[t]
\centering
\caption{Forward channels on the benchmark systems, over $K$ repetitions of $N=1000$
trajectories each, with the closed form as reference in the linear systems and an
$N_{\rm ref}=2\times10^{4}$ ensemble over ten seeds in the nonlinear ones. Errors in
parentheses are relative, to the reference for the estimate and to the estimate for the
oracle.}
\label{tab:forward}
\footnotesize
\begin{tabular}{@{}llrrr@{}}
\toprule
System & Channel & Reference & Estimate & Oracle\\
\midrule
2D linear & $T_{Y_0\to X_0}$ & 0.7714 & 0.793$\pm$0.073 (2.8\%) & 0.795$\pm$0.164 (0.2\%) \\
3D linear & $T_{Y_0\to X_0}$ & 1.3517 & 1.354$\pm$0.110 (0.2\%) & 1.337$\pm$0.160 (1.2\%) \\
3D linear & $T_{Y_0\to X_1}$ & 3.5244 & 3.486$\pm$0.294 (1.1\%) & 3.508$\pm$0.457 (0.6\%) \\
Duffing & $T_{Y_0\to X_0}$ & 3.3366 & 3.357$\pm$0.138 (0.6\%) & 3.334$\pm$0.267 (0.7\%) \\
FHN & $T_{Y_0\to X_0}$ & 1.1893 & 1.141$\pm$0.174 (4.1\%) & 1.213$\pm$0.162 (5.9\%) \\
Lorenz & $T_{Y_0\to X_0}$ & 9.7144 & 9.848$\pm$0.902 (1.4\%) & 9.836$\pm$0.864 (0.1\%) \\
\bottomrule
\end{tabular}
\end{table}

For the forward channels in Table~\ref{tab:forward}, estimates based on the filtered mean differ from the reference by $0.2$--$4.1\%$. The oracle estimates differ from the corresponding filtered-mean estimates by $0.1$--$5.9\%$. Using the true latent variables does not consistently improve the estimates, consistent with the population identity in Eq.~\eqref{eq:fwdmean}.

\begin{table}[t]
\centering
\caption{Reverse channels on the benchmark systems, under substitution of the posterior mean
and under $S=10$ joint draws per time step with grid regression, over $K=20$ trials. The last-but-one row has
population value exactly zero, so its entries are estimates rather than errors.}
\label{tab:reverse}
\footnotesize
\begin{tabular}{@{}llrrr@{}}
\toprule
System & Channel & Reference & Mean & Draws \\
\midrule
3D linear & $T_{X_0\to Y_0}$ & 0.4156 & $0.584\pm0.016$ (40.6\%) & $0.412\pm0.013$ (1.0\%) \\
3D linear & $T_{X_1\to Y_0}$ & 0.3227 & $0.455\pm0.008$ (41.1\%) & $0.323\pm0.007$ (0.0\%) \\
4D linear & $T_{X_0\to Y_0}$ & 0.3696 & $0.963\pm0.075$ (160.4\%) & $0.370\pm0.028$ (0.0\%) \\
4D linear & $T_{X_0\to Y_1}$ & 0.0338 & $0.077\pm0.031$ (127.7\%) & $0.032\pm0.012$ (5.6\%) \\
4D linear & $T_{X_1\to Y_0}$ & 0.2694 & $0.726\pm0.036$ (169.6\%) & $0.267\pm0.014$ (0.9\%) \\
4D linear & $T_{X_1\to Y_1}$ & 0.4921 & $1.229\pm0.038$ (149.7\%) & $0.495\pm0.018$ (0.5\%) \\
Duffing & $T_{X_0\to Y_0}$ & 1.1717 & $1.456\pm0.018$ (24.3\%) & $1.171\pm0.009$ (0.0\%) \\
FHN & $T_{X_0\to Y_0}$ & 0.0148 & $-0.041\pm0.014$ & $0.018\pm0.008$ \\
Lorenz & $T_{X_0\to Y_0}$ & 2.9651 & $2.963\pm0.179$ (0.1\%) & $2.956\pm0.173$ (0.3\%) \\
Lorenz & $T_{X_0\to Y_1}$ & $0$ (exact) & $0.144\pm0.195$ & $0.184\pm0.244$ \\
Duffing (s.d.) & $T_{X_0\to Y_0}$ & 1.6491 & $1.992\pm0.034$ (20.8\%) & $1.647\pm0.024$ (0.1\%) \\
\bottomrule
\end{tabular}
\end{table}

The reverse channels show a different pattern (Table~\ref{tab:reverse}). For the six linear channels, posterior-mean substitution overestimates the reference by $41$--$170\%$, whereas joint sampling with grid regression gives relative deviations of $0.0$--$5.6\%$. For example, in the four-dimensional system, the reference for $T_{X_1\to Y_1}$ is $0.4921$, the posterior-mean estimate is $1.229$ and joint sampling gives $0.495$. The deviations of the mean estimates from the reference fall from $24.3\%$ to $0.03\%$ in the Duffing oscillator and from $20.8\%$ to $0.14\%$ in its state-dependent diffusion variant. For FitzHugh--Nagumo, the reference is small and the estimates and standard deviations are reported in absolute units. In the nonzero Lorenz-63 channel, both estimates are close to the full-state reference.

The Lorenz-63 channel $T_{X_0\to Y_1}$ has zero population flow under the symmetric stationary law: the dynamics are invariant in distribution under $(x,y,z)\mapsto(-x,-y,z)$, so $\E[x\mid z]=0$ and the reduced functional vanishes. Without enforcing this symmetry, the mean and joint-draw estimates are $0.144\pm0.195$ and $0.184\pm0.244$, respectively; a separate binned evaluation on a long trajectory gives $0.002$. These results show the difficulty of estimating very weak or zero flows from finite records. This example also illustrates how a nonzero dynamical coupling can yield a zero information flow through symmetry.

\begin{figure}[t]
\centering
\includegraphics[width=0.88\textwidth]{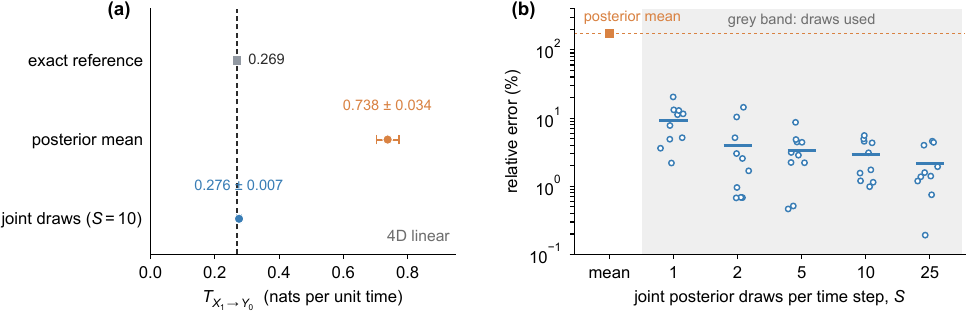}
\caption{\protect\SamplingLegend}
\label{fig:sampling}
\end{figure}

Figure~\ref{fig:sampling} isolates the effect of posterior sampling for one linear reverse channel. With only one joint draw per time step, the relative error of the mean estimate over repetitions decreases from $174\%$ to $5.5\%$. With $25$ draws it is $1.4\%$. The improvement is not monotone because regression and finite-record errors remain as the posterior sampling error decreases. Additional sampling experiments and results from individual trajectories are reported in Sec.~S3 of the Supporting Information.

\subsection{Computational scaling with the observed dimension}\label{sec:numdim}

For a fixed number of source basis functions, increasing $n_x$ does not increase the number of univariate regressions, although the filter and coefficient evaluations may become more expensive. To examine this scaling, consider $n_y=1$, $\dd X_j=(-\lambda X_j+gY)\dd t+\sigma_X\dd W_j$ for $j=1,\dots,n_x$ and $\dd Y=(\alpha X_1+\beta X_2-\gamma Y)\dd t+\sigma_Y\dd W_Y$, and let $n_x$ run from $2$ to $32$ with $N$, $S$, $B$ and $K$ held fixed. The closed subsystem $(X_1,X_2,Y)$ fixes the reference at $1.014$ in every dimension, and the number of source basis functions is two.

\begin{figure}[t]
\includegraphics[width=\textwidth]{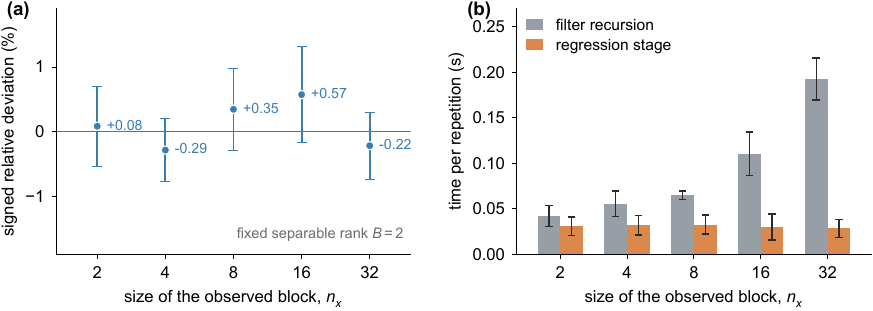}
\caption{\protect\NxLegend}
\label{fig:nx}
\end{figure}

The absolute relative deviation of the mean estimate is at most $0.58\%$ across the tested dimensions. The reverse regression stage takes approximately $29$--$33$ ms per repetition. Batched filter time increases from $0.042$ s at $n_x=2$ to $0.193$ s at $n_x=32$ (Fig.~\ref{fig:nx}).

\section{Diagnosing hidden ocean--atmosphere interactions in ENSO}\label{sec:enso}

\subsection{Physical setting and model structure}\label{sec:model}

El Ni\~no--Southern Oscillation (ENSO) exhibits large variations in event location, intensity and duration. Random wind bursts affect sea-surface temperatures on intraseasonal timescales, while ocean currents and thermocline adjustment act on longer timescales. Understanding their interactions requires information about both atmospheric variability and the subsurface ocean. Here we use $938$ monthly observations from January 1948 to February 2026: sea-surface temperature anomalies from ERSSTv5 \cite{Huang2017} and sea-level pressure from the NCEP--NCAR reanalysis \cite{Kalnay1996}. The observed block is $\bX=(T_C,T_E,I)$, with $T_C$ and $T_E$ representing the Ni\~no4 and Ni\~no3 temperature indices. The model index $I$ represents the background Walker circulation and is constructed from the eastern-minus-western equatorial Pacific pressure difference (Sec.~S4.1 of the Supporting Information). The latent block consists of the mixed-layer zonal current $u$, western-Pacific thermocline depth $h_W$ and wind-burst amplitude $\tau$.

We adopt a version of the multiscale coupled ocean--atmosphere model developed to capture ENSO complexity \cite{ChenFangYu2022}. It combines interannual ocean--atmosphere feedbacks, including the recharge oscillator \cite{Jin1997} and zonal advective feedback \cite{FangMu2018}, with intraseasonal wind bursts \cite{Thual2016} and low-frequency variation of the Walker circulation. The model variables are nondimensionalized; the scales for temperature anomalies, thermocline depth anomalies, current anomalies and time are $7.5$ K, $150$ m, $1.5$ m/s and two months, respectively \cite{ChenFangYu2022}. In the version used here, the drift equations are

\begin{align}
\dot T_C &= \tfrac12\gamma b_0\mu(T_C+T_E) - c_1(T_C)T_C + C_u
            + 0.2\,I u + \gamma h_W + 0.8\,\beta_E(I)\tau, \nonumber\\
\dot T_E &= \bigl(\tfrac32\gamma b_0\mu - c_2\bigr)T_E - \tfrac12\gamma b_0\mu T_C + \gamma h_W
            + \beta_E(I)\tau, \nonumber\\
\dot I &= -\lambda(I-m_I), \nonumber\\
\dot u &= -\tfrac12 a_1^c b_0\mu(T_C+T_E) - r u - 0.2\,\beta_E(I)\tau, \nonumber\\
\dot h_W &= -\tfrac12 a_2^c b_0\mu(T_C+T_E) - r h_W - 0.4\,\beta_E(I)\tau, \nonumber\\
\dot\tau &= -d_\tau\tau, \label{eq:enso}
\end{align}
with $c_1(T_C)=25(T_C+0.1)^2+0.9$ and $\beta_E(I)=0.15(2-I/5)$. Relative to Ref.~\cite{ChenFangYu2022} the seasonal modulation of $c_1$, $c_2$ and $\sigma_\tau$ is omitted and their annual-mean forms are retained. The model index $I$ enters the zonal advective coefficient as $\sigma=0.2I$. The Walker index evolves autonomously in this model and modulates other processes. The stochastic forcing has diagonal matrices $\bB_1=\mathrm{diag}(\sigma_C,\sigma_E,\sigma_I(I))$ and $\bB_2=\mathrm{diag}(\sigma_u,\sigma_h,\sigma_\tau(T_C))$, where $\sigma_E=0$ and
\begin{equation}\label{eq:sigtau}
\sigma_\tau(T_C)=0.9\,[\tanh(7.5\,T_C)+1].
\end{equation}
The remaining parameters and scaling are given in Sec.~S4.1 of the Supporting Information. Equation~\eqref{eq:sigtau} represents the modulation of wind-burst variability by central-Pacific temperature. Since the drift of $\tau$ is independent of $T_C$, the corresponding information flow is entirely diffusion-induced. This feedback provides an opportunity to assess the contribution of state-dependent noise to a hidden ocean--atmosphere interaction.

The filter is implemented on a fine time grid obtained by interpolating the monthly observations. We use the effective observed diffusion intensity $\mathbf S=\bB_1\bB_1^\top+\sigma_{\rm obs}^2\mathbf I_3$, with $\sigma_{\rm obs}=0.05$, in the gain and Riccati equation. The additional term regularizes the singular observed diffusion, and the initial covariance is obtained from the algebraic Riccati equation. The original monthly observations are the samples used for estimating the information flows. The reverse estimator uses the regression grid and bandwidth rule of Sec.~\ref{sec:alg}. For the reverse channels, we draw jointly from Gaussian posteriors with calibrated marginal variances, as described in Sec.~S4.2 of the Supporting Information. The resulting posterior approximates the continuous-observation posterior in Eq.~\eqref{eq:cond}. Sensitivity experiments in the Supporting Information examine the effects of effective diffusion regularization and covariance calibration.

Six latent-to-temperature flows are estimated. The three latent-to-$I$ flows vanish because the Walker index evolves autonomously in the model. All information-flow rates in this section are reported in nats per two months.

\subsection{Climatological network}\label{sec:network}

\begin{figure}[t]
\includegraphics[width=\textwidth]{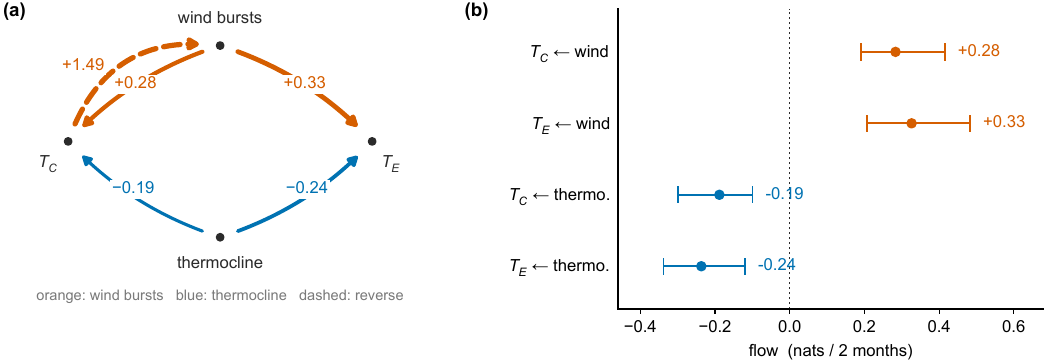}
\caption{\protect\NetworkLegend}
\label{fig:network}
\end{figure}

Figure~\ref{fig:network} shows the distinct roles of wind bursts and thermocline adjustment. Wind bursts contribute positively to the marginal entropy rates of both $T_C$ and $T_E$, with estimated flows of $+0.28$ (95\% bootstrap interval $[0.19,0.42]$) and $+0.33$, respectively. Thermocline adjustment contributes negatively to the two entropy rates, with flows of $-0.19$ and $-0.24$. The contrast is consistent with the generation of ENSO variability by rapid atmospheric forcing and its modulation by slower oceanic adjustment \cite{Fedorov2002,Burgers2005,Jin1997,Wyrtki1975}. For the warm-pool current, the estimated flow to $T_C$ is much smaller, $-0.02$ (interval $[-0.06,0.01]$), and the interval includes zero.

The reverse channel shown is the feedback from $T_C$ to $\tau$, with a flow of $+1.49$ (95\% bootstrap interval $[+0.96,+2.22]$) using calibrated posterior draws. Central-Pacific temperature modulates the wind-burst noise amplitude in Eq.~\eqref{eq:sigtau}. The positive flow measures the associated entropy-increasing contribution to the latent wind-burst process. This term arises entirely from the curvature of the conditional noise-intensity function in Eq.~\eqref{eq:reverse}, illustrating how stochastic forcing can transmit causal information even in the absence of a drift coupling. The estimate quantifies a feedback represented in the model using the distribution inferred from surface observations.

Posterior uncertainty is particularly important for this stochastic feedback. Substituting the filtered mean gives a much larger flow of $+15.67$. Joint samples from the uncalibrated Gaussian posterior give $+2.46\pm0.04$, where the uncertainty is the Monte Carlo standard error; the calibrated estimate is $+1.49\pm0.02$ in the same convention, using 48 draw sets. The positive contribution persists across these posterior representations, whereas its magnitude is sensitive to the treatment of uncertainty. For the calibrated draws, the Monte Carlo error is small relative to the record-based bootstrap interval. Sections~S3.5, S3.6 and S4.2 of the Supporting Information report the sampling protocol and sensitivity experiments.

\subsection{Change across the two epochs}\label{sec:epoch}

\begin{figure}[t]
\includegraphics[width=\textwidth]{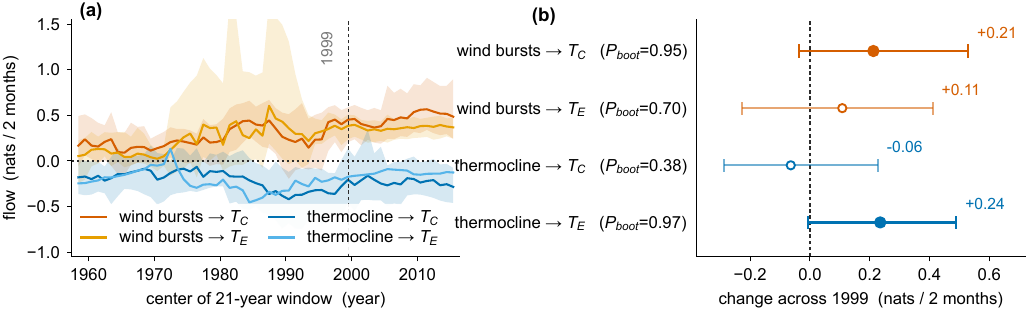}
\caption{\protect\EpochLegend}
\label{fig:epoch}
\end{figure}

We compare 1948--1998 with 1999--2026, following an epoch division motivated by earlier studies of ENSO variability \cite{FedorovPhilander2000,Kug2009,Sun2026}. The wind-burst flow to $T_C$ increases from $+0.24$ to $+0.45$, while the thermocline flow to $T_E$ becomes less negative, changing from $-0.37$ to $-0.13$. Figure~\ref{fig:epoch}(a) shows the evolution in overlapping 21-year windows, and Fig.~\ref{fig:epoch}(b) compares the two epoch estimates. In the bootstrap analysis, the later value exceeds the earlier one in $95\%$ and $97\%$ of replicate pairs, respectively. The bootstrap distributions favor positive changes, with stronger support for the thermocline channel; the 95\% percentile interval for the wind-burst difference includes zero. Together, the estimates suggest a shift toward a larger entropy-increasing contribution of wind bursts in the central Pacific and a smaller entropy-reducing contribution of thermocline adjustment in the eastern Pacific.

The mean raw east-minus-west pressure difference increases from $1.40$ to $2.01$~hPa across the same epochs. This change in the Walker circulation accompanies documented differences in the spatial character of ENSO and its background state \cite{FedorovPhilander2000,Kug2009}; an inverse recharge model also suggests changes in thermocline--wind coupling \cite{Sun2026}. The information-flow estimates complement these studies by quantifying changes in the entropy contributions under a common dynamical model. In particular, the flows depend on the sampled state distribution even when the model coefficients are held fixed.

\subsection{Phase dependence}\label{sec:phase}

We next examine how the information contributions depend on the ENSO phase. Warm months are defined by a dimensional Ni\~no4 or Ni\~no3 SST anomaly exceeding $+0.5\,{}^\circ$C, with neither below $-0.5\,{}^\circ$C. Cold months are defined by the reverse condition, and the remaining months are classified as neutral. The regressions and averages are computed separately for each subset using the same filtering output.

In warm months, the wind-burst flow to $T_C$ is $+0.47$ (95\% bootstrap interval $[0.11,0.91]$) and the thermocline flow to $T_E$ is $-0.37$ (interval $[-0.53,-0.18]$). In cold months, the wind-burst contribution to $T_C$ entropy becomes negative, $-0.14$ (interval $[-0.27,-0.02]$), and the interval for the thermocline flow to $T_E$ includes zero. The larger magnitudes of these two flows in warm months are consistent with a phase dependence of the diagnosed interactions, of interest in view of the well-known asymmetry between El Ni\~no and La Ni\~na events \cite{Jin2007,LevineJin2010,Levine2016,OkumuraDeser2010}. Section~S3.8 of the Supporting Information gives the remaining channels and their bootstrap intervals. As with the epoch and moving-window comparisons, the phase-dependent estimates characterize different subsets of the observational record through their empirical state distributions.

\section{Discussion and conclusion}\label{sec:concl}

Recovering causal information flow from partial observations and reconstructing the hidden dynamics are related but distinct problems. For the class of nonlinear stochastic systems considered here, the latent-to-observed flow depends on a regression in which the latent variable is the response. Its exact filtered conditional mean preserves the regression and hence the population flow, regardless of the posterior variance. In the opposite direction the latent variable is the predictor, so using its mean can alter the flow even with an exact filter. Joint posterior sampling recovers the distribution needed for this direction. These results identify different requirements on state estimation when the aim is to diagnose causal interactions rather than predict individual trajectories.

The analytical reductions eliminate full-state density estimation. For separable model coefficients, existing univariate information-flow formulations can be implemented using the inferred latent posterior, with the computational benefit depending on the number of source basis functions. Although the reductions exploit a particular dynamical structure, the probabilistic identities used to recover the two flows apply to exact non-Gaussian posteriors as well. This distinction opens the possibility of using other nonlinear filters to recover the relevant distributional information.

In the ENSO application, the method quantifies the entropy contributions of atmospheric wind bursts and oceanic thermocline adjustment from partially observed climate records. The reverse flow from central-Pacific temperature to wind-burst variability arises entirely from state-dependent stochastic forcing, and substituting the posterior mean gives a much larger estimate than sampling the posterior. The epoch and phase comparisons illustrate how the information contributions can vary with the state distribution of a coupled ocean--atmosphere system.

An important direction for future work is to quantify the propagation of model and filtering errors into information-flow estimates. The climate application uses an approximate posterior inferred from monthly observations; its bootstrap intervals characterize variability under the adopted estimation protocol. A controlled study using subsampled trajectories from the same ENSO model would help assess the effects of observation frequency and covariance calibration against a full-state reference. More generally, the different posterior requirements of the two directions could guide the construction and evaluation of learned stochastic reduced models \cite{ChenCGKN2025} and ensemble-based filtering methods for causal analysis. Extending the analytical reductions to a broader range of dynamical structures would further clarify which features of the hidden-state distribution are needed to diagnose causal interactions.

\section*{Author contributions}
Y.~Yang: Conceptualization, Methodology, Software, Validation, Formal analysis, Visualization, Writing -- original draft. N.~Chen: Methodology, Formal analysis, Writing -- review and editing. J.~Cheng: Conceptualization, Supervision, Resources, Funding acquisition, Investigation, Methodology, Formal analysis, Writing -- review and editing.

\section*{Conflict of interest}
The authors declare that they have no known competing financial interests or personal relationships that could have appeared to influence the work reported in this paper.

\section*{Data availability}
The observational record analyzed here is openly available \cite{Huang2017,Kalnay1996}. The derived series and the code will be deposited in an open repository on acceptance; before publication they are available from the authors upon reasonable request.

\section*{Supporting Information}
The Supporting Information is supplied as a separate PDF file. It provides the setting and regularity assumptions, the detailed algebra behind Theorems~\ref{thm:forward} and \ref{thm:reverse}, additional numerical checks of the two analytic reductions, and the model parameters and processing protocol of the Pacific application.

\section*{Generative AI disclosure}
During the preparation of this work the authors used AI-assisted tools to improve the language and readability of the manuscript and to support implementation of the reverse-flow grid regression. After using this tool, the authors reviewed and edited the content as needed and take full responsibility for the content of the published article.

\section*{Acknowledgments}
The authors thank Nan Chen for helpful discussions. This work was supported by China's National Key Research and Development Programs (No.~2024YFA1012401), China's National Natural Science Foundation (Nos.~12241103, 12571458), the Program for Innovative Research Team of Shanghai University of Finance and Economics (No.~2022110917), the Fundamental Research Funds for the Central Universities (No.~2025110603), and funds from the Laboratory of Mathematics for Nonlinear Science, Fudan University.

\bibliography{refs_paperII}

\section*{Figure legends}

\noindent\textbf{Figure~\ref{fig:overview}.} \OverviewLegend

\noindent\textbf{Figure~\ref{fig:sampling}.} \SamplingLegend

\noindent\textbf{Figure~\ref{fig:nx}.} \NxLegend

\noindent\textbf{Figure~\ref{fig:network}.} \NetworkLegend

\noindent\textbf{Figure~\ref{fig:epoch}.} \EpochLegend

\end{document}